\documentclass[a4paper,11pt]{article}
\usepackage{jinstpub} 
\usepackage{lineno}
\usepackage{siunitx}

\title{\boldmath The ALICE 3 Outer Tracker: design challenges and current R\&D status}

\collaboration[c]{on behalf of the ALICE collaboration}

\author{B.-M. Blidaru}
\affiliation{GSI Helmholtzzentrum f\"ur Schwerionenforschung GmbH, Darmstadt, Germany}

\emailAdd{m.blidaru@cern.ch}

\abstract{ALICE 3 is a proposed next-generation heavy-ion experiment at the LHC, designed for precision measurements of strongly interacting matter at high interaction rates. Its Outer Tracker (OT) will instrument approximately \qty{41}{\meter\squared} with monolithic active pixel sensors while targeting a material budget of 1\% of a radiation length per sensitive layer. This combination motivates the development of low-power sensors, industrial-scale module assembly, lightweight mechanics and direct air cooling, as well as dedicated powering and readout architectures. This contribution presents the current design and R\&D status, with particular emphasis on hybrid serial powering, the alternative two-stage DC--DC conversion scheme and the sensor-to-sensor readout architecture.}


\begin{document}
\maketitle
\flushbottom

\section{A novel detector for heavy-ion physics at the LHC}
\label{sec:intro}

ALICE 3, proposed for installation during the fourth long shutdown of the Large Hadron Collider (LHC), targets precision measurements of heavy-quark transport and hadronisation in the quark--gluon plasma, rare multi-charm hadrons, and thermal radiation through low-mass dielectrons, among other physics goals~\cite{loi}. This requires excellent pointing and momentum resolution, efficient reconstruction of low-momentum particles, large acceptance and continuous readout at interaction rates of up to \qty{200}{\kHz} in Pb--Pb collisions and approximately \qty{24}{\MHz} in pp collisions.

The all-silicon tracking system operates in a \qty{2}{\tesla} solenoidal field, complemented by Time-of-Flight, Ring-Imaging Cherenkov and Muon-Identification detectors. It consists of an Inner Tracker (IT) and an Outer Tracker (OT). The IT comprises five Middle Layers (ML) surrounding a retractable Vertex Detector (VD), housed in a secondary vacuum, that has three cylindrical layers of wafer-scale bent monolithic pixel sensors building on the technological developments of ITS3~\cite{its3}, and which gets as close as \qty{5}{\mm} from the beam axis during operation.

The OT provides the lever arm for momentum determination, improves pattern recognition and enables efficient matching to the particle-identification detectors. It consists of three barrel layers at radii of 47.4, 62, and \qty{82}{\cm} and six disks on either side of the interaction point. 
The nominal tracking acceptance is $|\eta|<2.5$. With a total geometrical area of \qty{\sim 41}{\meter\squared}, the OT will constitute the largest pixel tracking detector ever built, while targeting a material budget of only 1\% of a radiation length ($X_0$) per sensitive layer.


\section{Sensor and module development}

A common sensor development program in the TPSCo \qty{65}{\nm} CMOS imaging process, ALMIRA~\cite{almira}, 
has been established to exploit synergies between the different tracking subsystems. 
The project relies on a common pixel matrix architecture, sharing the pixel layout, analogue front-end circuitry, matrix readout and control logic across the different sensor implementations. 

Two ASICs are being developed within this framework: ALMIRA-V, a large-format sensor with a pixel pitch of \qty{10}{\um} optimised for the VD, and ALMIRA-T, a reticle-sized sensor (\qtyproduct[product-units=single]{2.9 x 2.5}{\cm\squared}) with a pixel pitch of \qty{20}{\um} or larger, designed to address the similar requirements of the ML and OT, thereby reducing the development effort and facilitating large-scale production and qualification.

ALMIRA-T builds upon ALPIDE and MOSAIX~\cite{mosaix} developments and has an architecture based on a hierarchy of pixel macros, end-of-column circuits and fabric nodes for hit-driven data collection and packet formation. It targets a hit time resolution of \qty{100}{\ns} or better, and a power density below \qty[per-mode=symbol]{40}{\milli\watt\per\square\cm}, excluding power regulation overhead. Time-over-threshold (ToT) information complements the dedicated PID detectors by distinguishing particles of identical mass-to-charge ratio, such as deuterons and $^4$He nuclei, through deposited charge.

For a fixed area and per-pixel fake-hit rate, the noise contribution scales inversely with the square of the pitch. Larger pixels reduce the number of channels, lowering data traffic and potentially matrix power. This must be balanced against spatial resolution, charge-collection time, charge sharing and radiation-induced degradation. In-beam measurements of Analogue Pixel Test Sensors (APTS)~\cite{apts} are used to investigate these trade-offs and show an optimization path for pitches in the \qtyrange{20}{30}{\um} range. Further prototypes incorporating the complete front-end and digital readout are required to establish the achievable fake-hit rate and timing performance.

The baseline module consists of $2\times4$ thinned ALMIRA-T sensors mounted on a Cu-polyimide flexible printed circuit (FPC). Aluminum wedge wire bonds connect the sensors to the FPC, while zero-insertion-force (ZIF) connectors allow module interconnection and replacement. A graphite foil spreads heat and a carbon-fibre grid provides stiffness. Production and qualification of approximately \num{10000} modules requires automated assembly alongside industrial partners, metrology, electrical testing and traceability.

\section{Mechanics and cooling}
\begin{figure}[htb!]
\centering
\includegraphics[width=.47\linewidth]{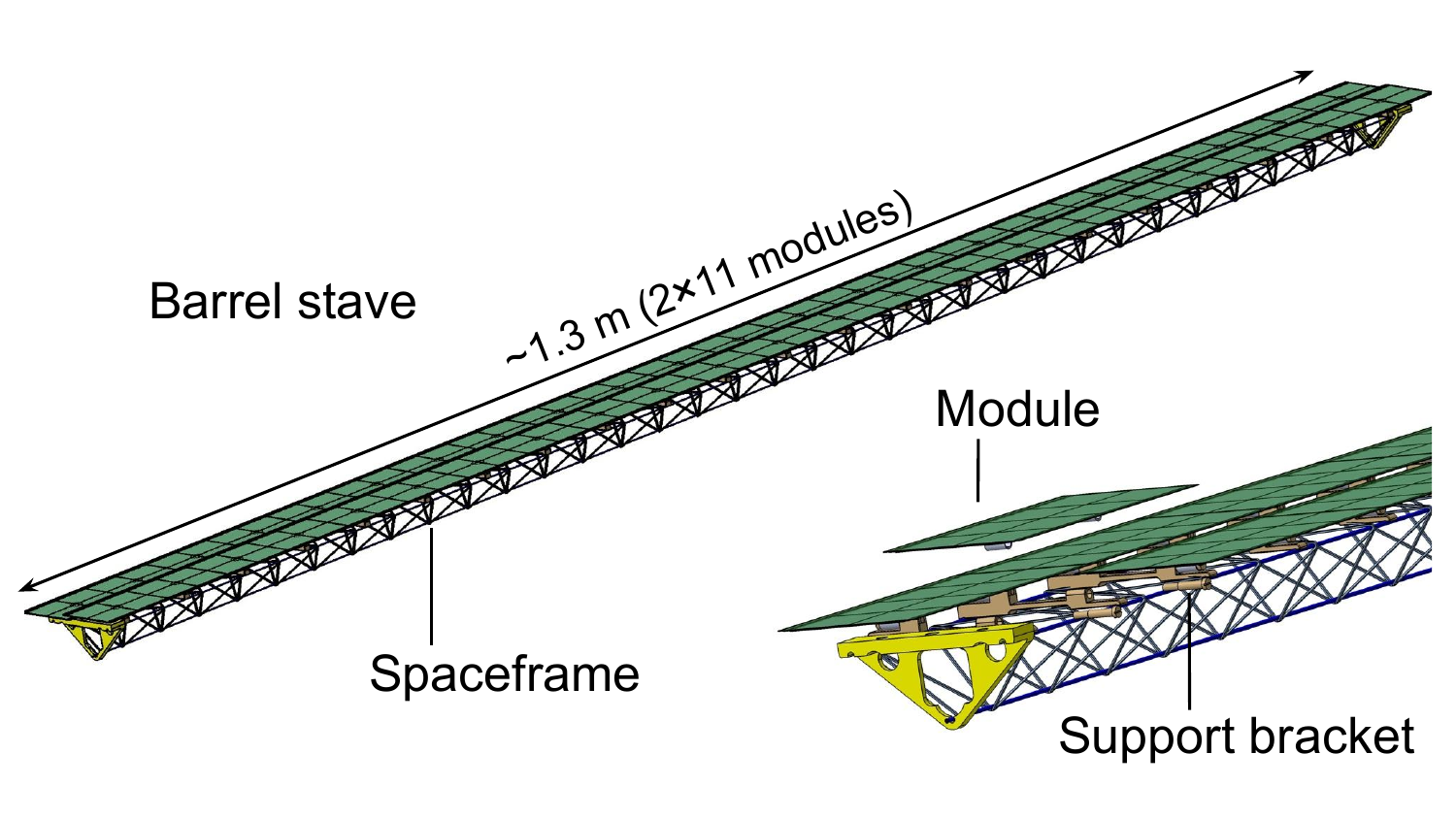}\hfill
\includegraphics[width=.51\linewidth]{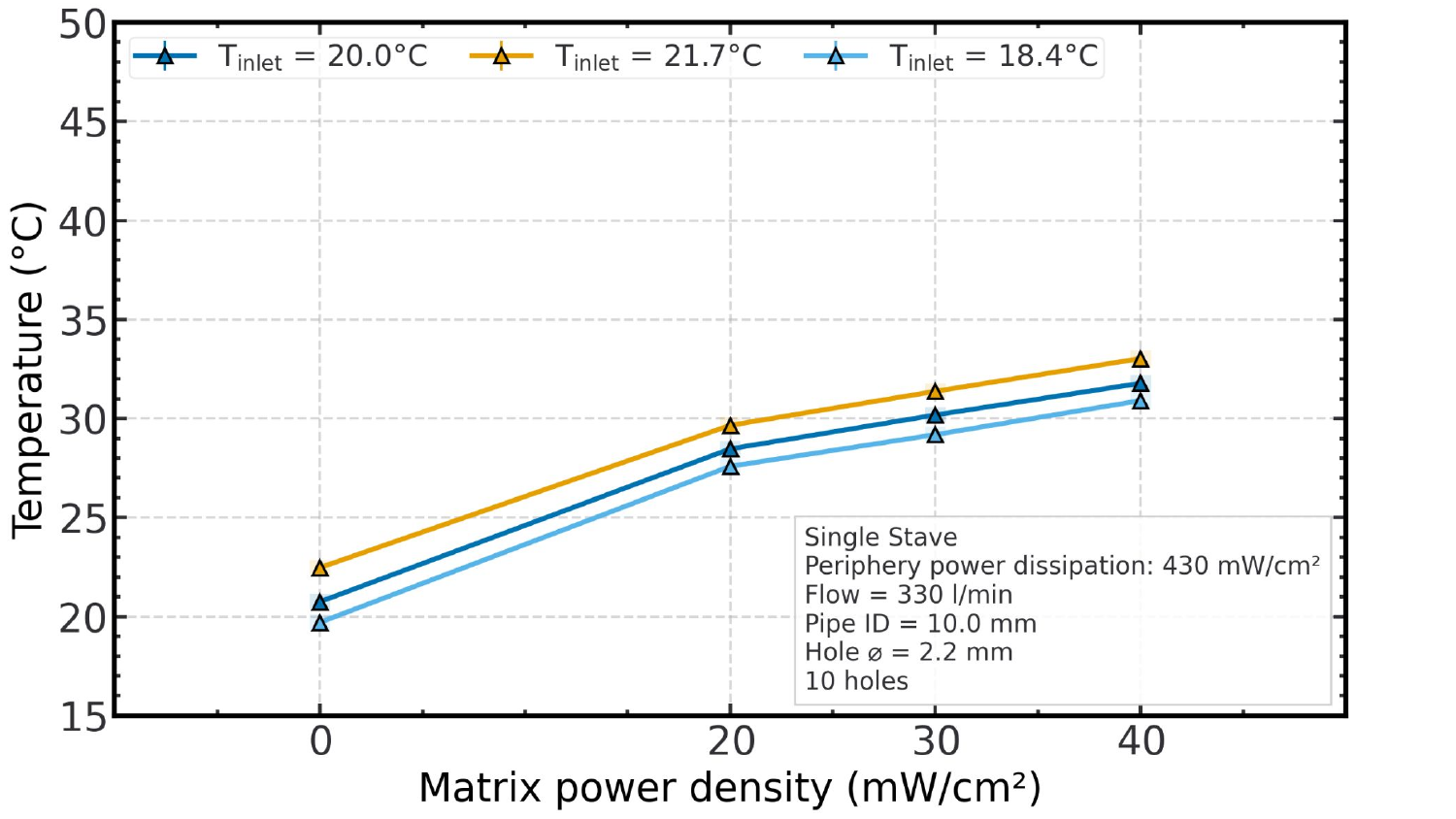}
\caption{Left: Mechanical design of the OT barrel stave. Right: Average stave temperature as a function of matrix power density, for a conservative periphery power density of \qty[per-mode=symbol]{430}{\milli\watt\per\square\cm}, including for the serial-powering overhead. At the nominal matrix power density of \qty[per-mode=symbol]{30}{\milli\watt\per\square\cm} and an inlet pressure of \qty{1.7}{\bar}, average temperatures below the target of \qty{30}{\celsius} are achievable.}
\label{fig:cooling}
\end{figure}

Each barrel stave is approximately \qty{1.3}{\meter} long and carries two staggered rows of 11 modules, each row forming a half-stave. The modules are mounted on a triangular carbon-fibre spaceframe with integrated cooling pipes (Fig.~\ref{fig:cooling}, left). The disks follow the same concept, with staves of variable length and adapted module formats to maximise the coverage around the beam pipe. Prototypes of the barrel stave are being manufactured to validate mechanical tolerances, deformations under load and the integration of services.

Direct air cooling is the baseline, avoiding liquid coolant circuits and their connections within the active detector volume. Air jets delivered through holes in pipes integrated in the spaceframe cool the modules directly. The design must remove heat from both the matrix and the more power-intensive sensor periphery, and maintain an average sensor temperature below \qty{35}{\celsius}, limiting temperature gradients and avoiding excessive vibration. For the conservative serial-powering scenario, tests with a \qty{10}{\mm} inner-diameter pipe and \qty{2.2}{\mm} holes at a flow of \qty[per-mode=symbol]{330}{\liter\per\minute} and \qty{1.7}{\bar} gauge inlet pressure demonstrate the feasibility of the concept (Fig.~\ref{fig:cooling}, right). Airflow-induced vibrations of modules result in typical displacements of \qty{3.3}{\um}, below the \qty{5}{\um} requirement.

MADHAT silicon prototypes were designed to reproduce the sensor geometry and heat distribution using resistive heaters and temperature-sensing structures~\cite{madhat}. Over 100 modules have been produced to validate the stave cooling concept and establish the production pipeline, including assembly, handling, metrology and quality assurance procedures. Further work addresses full-system airflow distribution, pressure losses, thermal uniformity and disk cooling.

\section{Powering and readout}

\textbf{Power distribution}

Direct parallel powering is impractical: a barrel stave would draw about \qty{43}{\ampere} at \qty{1.2}{\volt} (\qty{51}{\watt} useful power). For external services placed \qty{15}{\meter} away (one-way), conductors sized to limit resistive losses would exceed the available space for electrical and optical services. Two other architectures are therefore pursued: hybrid serial powering as the development baseline and two-stage DC--DC conversion as the principal alternative.

\begin{figure}[htbp]
\centering
\includegraphics[width=\linewidth]{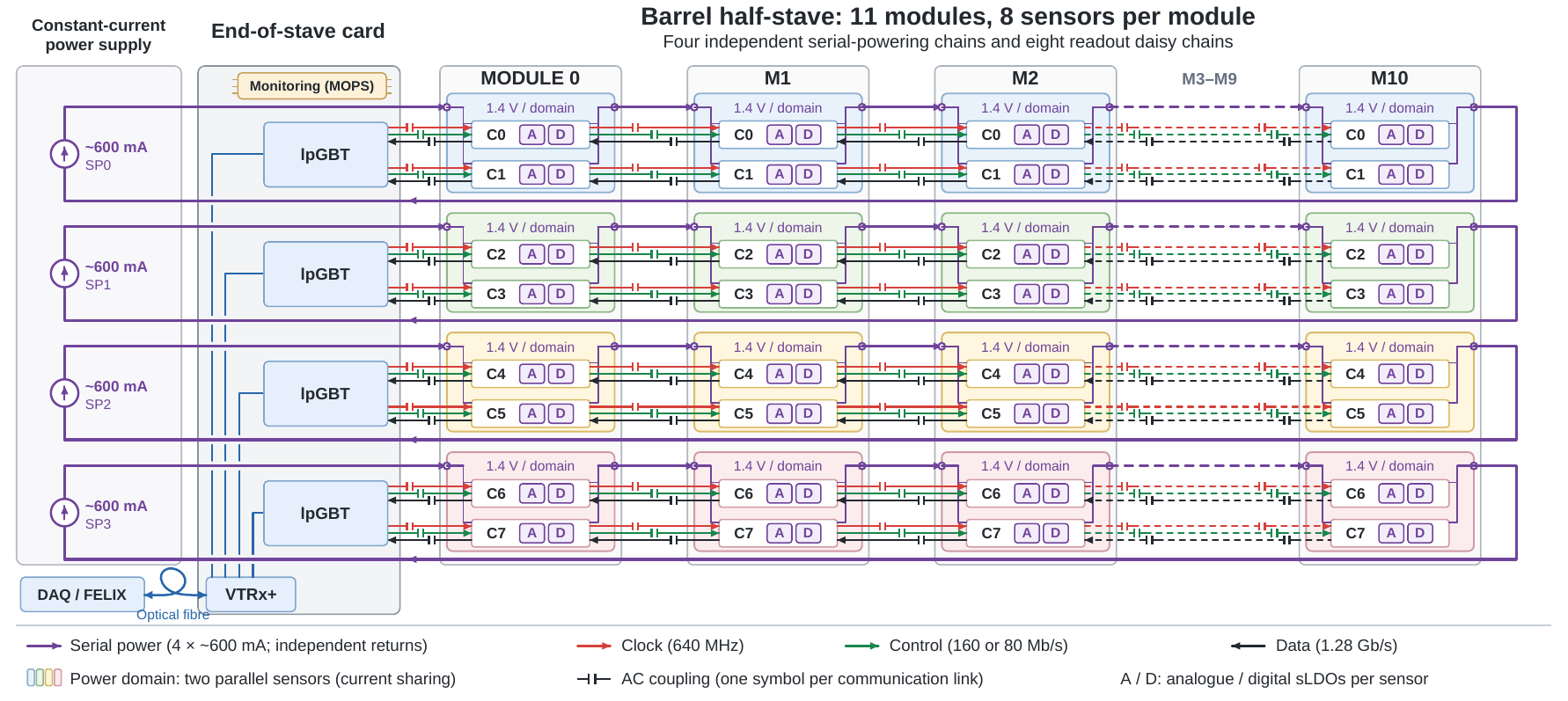}
\caption{Hybrid serial-powering baseline and readout architecture shown for one barrel half-stave: four independent serially-powered chains, each comprising 11 stages of two sensors in parallel, alongside eight daisy-chains for communication and control.}
\label{fig:serial}
\end{figure}

Serial powering distributes a constant current through successive power domains, adding their voltages rather than their currents. A shunt low-dropout regulator (sLDO) provides a stable local voltage and shunts surplus current to accommodate load variations. A hybrid topology is proposed for the OT (see Fig.~\ref{fig:serial}), where the eight sensors of a module are divided into four domains of two sensors connected in parallel.
The corresponding domains on successive modules form four independent chains per half-stave, each comprising 11 stages. This segmentation reduces the number of regulators sharing current within each domain and limits the propagation of certain failure modes, at the expense of additional supply channels and service conductors.

For a useful sensor current of about \qty{250}{\mA} and a current margin of 20\%, the chain current is approximately \qty{0.6}{\ampere}. 
With a nominal voltage headroom of \qty{0.2}{\volt}, the regulation efficiency is approximately 71\%, implying a total regulation loss of about \qty{10}{\watt} per half-stave. The RD53 sLDO architecture~\cite{rd53} is being ported to the CMOS technology used in the ALMIRA sensors, with standalone regulator chiplets serving as a qualification platform prior to potential integration into the final ALMIRA-T sensor. 

Initial tests with a small number of RD53b regulators have demonstrated stable voltage regulation in both parallel and series-parallel configurations. A large-scale, configurable demonstrator employing RD53b regulators and, subsequently, the ported sLDO chiplets is planned for 2027--2028 to systematically investigate current sharing, startup behaviour, load transients, regulation margins and failure propagation in chains of up to 11 stages, including realistic sensor loads. These studies will also establish whether a larger number of regulators can be operated reliably in parallel, potentially reducing the number of independent powering chains and associated services, and quantify the implications for regulation efficiency and fault tolerance. Open-circuit failures require particular attention, as they can interrupt an entire chain unless a dedicated power bypass mechanism is implemented. Floating local grounds introduce additional challenges in signal transmission, potential substrate biasing and monitoring.

The principal alternative employs a two-stage DC--DC conversion architecture. One bPOL48V converter per half-stave, located on the End-of-Stave (EoS) card, steps down the external \qty{48}{\volt} supply to approximately \qty{6}{\volt}. This intermediate voltage is distributed along the half-stave, with the final regulation to \qty{1.2}{\volt} performed on the modules by custom DC--DC converters based on the iPOL development~\cite{ipol}. The expected combined conversion efficiency is around 63\%, excluding cable losses. This architecture reduces external service currents and avoids floating sensor grounds, but introduces additional material and localised heat sources at both the module and EoS levels.
Its implementation requires the development and qualification of an iPOL converter meeting the sensor voltage and current requirements, with particular attention to switching noise, radiation tolerance and thermal integration.

The comparison between the two powering architectures must ultimately account for the overall material distribution, including services routed within the detector acceptance, rather than conversion efficiency alone.

\vspace{5pt}
\textbf{Readout and detector control}

The baseline readout exploits the low occupancy of the OT to aggregate data directly in the sensors. Chips at corresponding positions on successive modules form eight independent daisy chains per barrel half-stave. Each sensor combines locally generated packets with the incoming data stream and forwards them towards the EoS. Clock and control/configuration are also distributed through point-to-point links. The reference high-speed data rate is \qty[per-mode=symbol]{1.28}{\giga\bit\per\second} per chain (DDR), with a dedicated \qty{640}{\MHz} clock. This topology limits individual link lengths to the spacing between adjacent modules and allows identical module layouts throughout a lane. Floating grounds in serial powering require AC coupling of the differential clock, control and high-speed data interfaces.

To mitigate the failure of individual sensors, bypass links to the next-but-one chip and duplicated sensor inputs and outputs are being considered. A redundant entry at the EoS allows the first chip of a chain to be skipped. The implementation must be validated for signal integrity, clock propagation, power consumption, fault recovery and the additional routing and coupling-capacitor requirements on the FPC. This readout bypass is distinct from a bypass of a serial-power stage.

The EoS card is the gateway to the off-detector electronics. In the reference barrel configuration it serves two half-staves with six lpGBT transceivers/transmitters and two VTRx+ optical modules, providing data aggregation, clock and control distribution and electro-optical conversion. A smaller variant serves individual disk lanes. Independent monitoring of voltages, currents and temperatures, together with hardware interlocks, is foreseen, with MOPS~\cite{mops} under evaluation for monitoring. The EoS accommodates local power conversion and, for the DC--DC alternative, bPOL48V converters; its compact integration and heat removal remain challenges.

\section{Conclusions}
The ALICE 3 Outer Tracker combines large-area monolithic pixel sensors, lightweight mechanics, direct air cooling and dedicated powering and readout architectures to meet stringent material budget and performance requirements.
The R\&D programme now focuses on technology qualification, system-level validation and the establishment of scalable production and quality-assurance procedures.
These activities are progressing within a tight schedule towards detector construction and installation during LS4.

\end{document}